\documentclass[aps,pra,reprint,superscriptaddress,secnumarabic,floatfix]{revtex4-2}
\usepackage[utf8]{inputenc}

\usepackage{amsmath}
\DeclareMathOperator*{\argmin}{argmin}
\usepackage{amssymb}
\usepackage{graphicx}
\usepackage[colorlinks=true, allcolors=blue]{hyperref}

\usepackage{orcidlink} 
\usepackage{dcolumn}
\usepackage{bm}
\usepackage{placeins}
\usepackage{braket}
\usepackage{color,soul}

\newcommand{\nocontentsline}[3]{}
\newcommand{\tocless}[3]{\bgroup\let\addcontentsline=\nocontentsline#1{#3}\egroup}

\begin{document}

\title{Site-resolved observation of the superfluid to Bose-glass transition in an optical quasicrystal}
\author{Zhuoxian (Chelsea) Ou}
\author{Leanne Reeve}\email{lcr37@cam.ac.uk}
\author{Qijun Wu}
\author{Baptiste Lerat}
\author{Yuchen Zhang}
\author{Yong-Guang Zheng}\email{ygz21@cam.ac.uk}
\author{Ulrich Schneider}\email{uws20@cam.ac.uk}
\affiliation{Cavendish Laboratory, Department of Physics, University of Cambridge, Cambridge CB3 0US, United Kingdom}

\date{\today}
\begin{abstract}
Quasicrystals are long-range ordered yet non-periodic, giving rise to distinctive localization and topological properties. In ultracold-atom quantum simulators, their aperiodic structure has so far prevented site-resolved imaging, restricting studies of their quantum phases to momentum space.
Here, we use a quantum gas magnifier to image ultracold bosons in an eight-fold rotationally symmetric optical quasicrystal with single-site resolution, and observe the transition from a superfluid to a Bose glass in real space. From each image, we reconstruct the underlying lattice structure and map the site occupations into configuration space, which labels every site by its local environment. We find that the Bose glass forms first at the low-density edge of the trapped cloud. Once formed, it not only halts global mass transport but also freezes the local site occupations in a configuration distinct from the ground state, consistent with non-ergodic behavior. These results establish site-resolved optical quasicrystals as a platform for exploring phenomena such as topological pumping, quench dynamics and, most notably, many-body localization in two dimensions.
\end{abstract}
\maketitle

\noindent \textbf{Introduction.}
Quasicrystals~\cite{Shechtman1984,Bindi2009} are long-range ordered but lack the periodicity of conventional crystals, resulting in a rich range of unique properties and phenomena including fractal energy spectra~\cite{Tanese2014,Rajagopal2019} and localization transitions~\cite{Sbroscia2020,Yu2023}. Quasiperiodicity also appears naturally in twisted van der Waals materials: Two lattices stacked at an incommensurate angle form a Moiré pattern that never repeats~\cite{Lai2025}, and bilayer graphene twisted by 30° is a twelve-fold quasicrystal~\cite{Ahn2018}. As in any real solid-state material, however, their physics is complicated by defects, finite domain sizes, and phonons, and systematic studies are hampered by limited tunability.

Quantum simulators based on ultracold atoms in optical lattices offer a clean and tunable alternative~\cite{Gross2017}. 
Previous works~\cite{Fallani2007,Roux2008,Deissler2010, Zhang2015,Niederle2015,Yao2020,Gautier2021,Johnstone2021,Zhu2023,Yu2023} studying weakly interacting  bosons in quasiperiodic lattices have established the presence of two ground-state phases:
In addition to the well-known superfluid (SF) phase there exists the Bose glass (BG), a localized but compressible phase without long-range phase coherence~\cite{Giamarchi1988,Fisher1989}, in which the atoms accumulate on low-lying lattice sites. The transition from SF to BG can be directly tuned via the lattice depth, since tunneling decreases for deeper lattices while the quasiperiodic modulation of on-site energies increases.

While the localized BG was originally introduced as a ground state, a natural
question is whether its localization also persists out of equilibrium, i.e., whether it is an
example of many-body localization (MBL)~\cite{Abanin2019, Sierant2025}. The existence of MBL in  dimensions higher than one is far from clear even on pre-asymptotic timescales, since, for random disorder, rare regions of weak disorder are expected to seed thermalizing avalanches that efficiently destroy
it~\cite{DeRoeck2017}. Quasicrystals host no such rare regions, making them the natural
platform to search for MBL in 2D~\cite{Crowley2022,Agrawal2022, Szab2020}.

In two-dimensional quasicrystals, the SF-BG transition has so far only been studied in momentum space~\cite{Yu2023}.
For periodic lattices, single-site-resolved imaging is routinely achieved using quantum gas microscopes~\cite{Bakr2009,Sherson2010}. Their adaptation to genuine quasicrystalline systems is however far from straightforward, since here all lattice sites differ in their shape and on-site trapping frequencies,  posing a significant challenge for conventional cooling schemes such as Raman sideband cooling.

\begin{figure}[!ht]
\centering
\includegraphics[width=\linewidth]{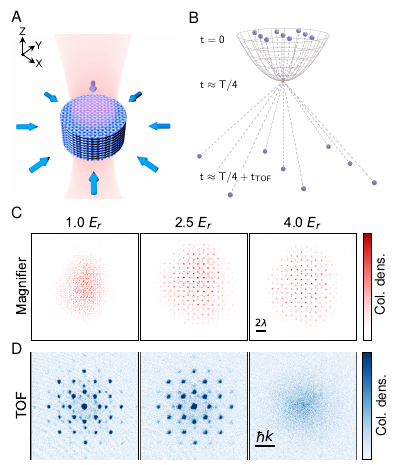}
\caption{\label{fig:schematics} Quantum gas magnifier for an optical quasicrystal. (A) Experimental setup. A BEC of $^{39}$K is loaded into an optical quasicrystal formed by superimposing eight laser beams in the horizontal plane (blue arrows). A strong vertical lattice ($\mathrm{Z}$ direction, not shown) creates a stack of two-dimensional layers. The vertical dipole trap (red beam) generates the harmonic trapping potential for the quantum gas magnifier. (B) Working principle of the magnifier. The atoms first undergo an approximately quarter-period oscillation in a strong harmonic trap that maps initial position to velocity and is followed by a free TOF expansion. (C) Single-site-resolved in-situ images of the eight-fold rotationally symmetric optical quasicrystal using the quantum gas magnifier. Raw images are smoothed using a Gaussian filter with width 1 pixel. (D) Direct TOF images (without magnifier) at the same lattice depths as in (C).}
\end{figure}

An alternative approach is a quantum gas magnifier (QGM)~\cite{Murthy2014,QGMa2021,Brggenjrgen2024,FermionicQGM,Zhao2025,Chisholm2026,Morris2026}, which uses matter-wave optics to magnify the spatial structure of the quantum gas prior to imaging, see Fig.~\ref{fig:schematics}B.  
Here, we implement this scheme for ultracold bosons loaded into an eight-fold rotationally symmetric optical quasicrystal (8QC)~\cite{Viebahn2019,Sbroscia2020}, which can be viewed as two square lattices twisted by 45°. We achieve a magnification of $\approx55$, such that the typical lattice spacing is magnified to $\approx 20\,$\textmu$\mathrm{m}$ and can easily be resolved using standard absorption imaging. This allows us to study the quasicrystal with single-site resolution and to directly reconstruct the underlying lattice geometry from the bosons' density distribution. For the first time, we study the microscopic behavior of the system across the SF-BG transition and find that localization not only blocks global mass transport, but also freezes the local on-site occupations in a state distinct from ground-state predictions. This behavior makes the system a promising platform for studying MBL in 2D.\\

\noindent \textbf{Two-dimensional optical quasicrystal.}
The experiment starts with a Bose-Einstein condensate (BEC) of approximately $2\times10^5$ $^{39}\mathrm{K}$ atoms in the $\ket{F=1,m_F=1}$ state held in a crossed-dipole trap~\cite{Yu2023}.
We set the scattering length to $a_s=10\,a_0$, where $a_0$ is the Bohr radius, using a broad Feshbach resonance at approximately $403\,\mathrm{G}$~\cite{DErrico2007,Fletcher2017}. An additional dipole beam in the vertical ($\mathrm{Z}$) direction confines the atom cloud horizontally with a trap frequency of initially  $\omega/2\pi= 136\,\mathrm{Hz}$.  
The atoms are then adiabatically loaded into an eight-fold rotationally symmetric optical quasicrystal (8QC)~\cite{Sbroscia2020,Yu2023} at a variable lattice depth $V_{\mathrm{lat}}$. This lattice is generated by superimposing four mutually detuned retro-reflected laser beams at angles of $45^\circ$ between them in the horizontal plane, resulting in a potential given by:
\begin{equation}
\begin{split}
&V(\mathbf{x})=V_{\mathrm{lat}}\sum^4_{i=1}\sin^2(\mathbf{k}_i\cdot\mathbf{x}+\phi_i),\\
    &\mathbf{k}_i\in\frac{2\pi}{\lambda_{\mathrm{lat}}}\left\{\begin{pmatrix} 1\\0  \end{pmatrix},\begin{pmatrix} 0\\1  \end{pmatrix},\frac{1}{\sqrt{2}}\begin{pmatrix} 1\\1  \end{pmatrix},\frac{1}{\sqrt{2}}\begin{pmatrix} 1\\-1   \end{pmatrix}\right\},
    \end{split}
    \label{eq:QC}
\end{equation}
where $V_{\mathrm{lat}}$ is the lattice depth, $\mathbf{k}_i$ denotes the wavevector of the lattice along direction $i$, $\lambda_{\mathrm{lat}}=726\,\mathrm{nm}$ is the wavelength of the lattice beams~\cite{Sbroscia2020,Yu2023}, and $\phi_i$ is the offset phase of lattice $i$. 

In addition, we ramp up a strong vertical $\mathrm{Z}$ lattice to a depth of $20\,E_{r}$ that slices the cloud into a stack of approximately independent quasi-two-dimensional (2D) systems, see Fig.~\ref{fig:schematics}A.
We define the single-photon recoil energy as $E_{r} = 2\pi^2\hbar^2/(m\lambda_{\mathrm{lat}}^2)$, where $\hbar$ is the reduced Planck constant, and $m$  denotes the mass of the atom.

For bosons with contact interactions, the continuum Hamiltonian is given by
\begin{equation}
\begin{split}
\hat{\mathcal{H}} &= \int d\mathbf{x} \, \hat{\Psi}^\dagger(\mathbf{x}) \left[ -\frac{\hbar^2}{2m} \nabla^2
+ V(\mathbf{x}) \right] \hat{\Psi}(\mathbf{x}) \\
&+ \frac{g_{\mathrm{2D}}}{2} \int d\mathbf{x} \, \hat{\Psi}^\dagger(\mathbf{x}) \hat{\Psi}^\dagger(\mathbf{x}) \hat{\Psi}(\mathbf{x}) \hat{\Psi}(\mathbf{x}),
\end{split}
    \label{equ:hamiltonian_cont}
\end{equation}
where $\hat{\Psi}^\dagger(\mathbf{x})\,(\hat{\Psi}(\mathbf{x}))$ is the bosonic field creation (annihilation) operator at position $\mathbf{x}$, $g_{\mathrm{2D}}=\sqrt{8\pi}\hbar^2 a_s/ml_z$ is the 2D coupling constant \cite{Petrov2000}, $l_z=\sqrt{\hbar/m\omega_z}$, and $\omega_z$ is the on-site trapping frequency of the $\mathrm{Z}$ lattice.

In the absence of interactions, the single-particle ground state in the 8QC localizes at a critical lattice depth of  $V_{\mathrm{lat},c}^0=1.78(2)\,E_r$~\cite{Szab2020,Sbroscia2020}.
Weak interactions shift the Bose-glass transition to deeper lattices~\cite{Johnstone2021, Gautier2021}, and the shift scales with density $n$ as $V_{\mathrm{lat},c}-V_{\mathrm{lat},c}^0\propto \sqrt{n}$, see SM for details.

For lattice depths between $1-9\,E_r$, the spectrum of the 8QC contains a well-separated lowest band~\cite{Gottlob2023} that can be described by a 2D Bose-Hubbard model whose tunneling, on-site energy, and interaction terms are all site dependent~\cite{Gottlob2023,Yu2023,Song2026}:
\begin{equation}
    \hat{H}=-\sum_{i\neq j}{J_{ij}\hat{a}_i^{\dagger}\hat{a}_j}+\sum_i{\frac{U_i}{2}\hat{n}_i(\hat{n}_i-1)}+\sum_i{(\epsilon_i+V_i^{\mathrm{trap}}) \hat{n}_i}.
    \label{equ:hamiltonian}
\end{equation}
Here $\hat{a}_i^{\dagger}\,(\hat{a}_i)$ denotes the creation (annihilation) operator for bosons on site $i$ and $\hat{n}_i=\hat{a}_i^{\dagger}\hat{a}_i$ is the local number operator. $U_i\propto a_s$ represents the strength of the on-site interaction of site $i$, $\epsilon_i$ is the contribution to its on-site energy due to the quasiperiodic lattice, and $V_i^{\mathrm{trap}}$ is the contribution from the dipole traps. Finally, $J_{ij}$ denotes the tunneling amplitude between sites $i$ and $j$. 
The lattice sites sit on the vertices of the aperiodic Ammann-Beenker tiling~\cite{Beenker1982} (see SM), which is an eight-fold symmetric cousin of the well-known Penrose tiling~\cite{Debruijn1981}.

\begin{figure}[!t]
\centering
\includegraphics[width=\linewidth]{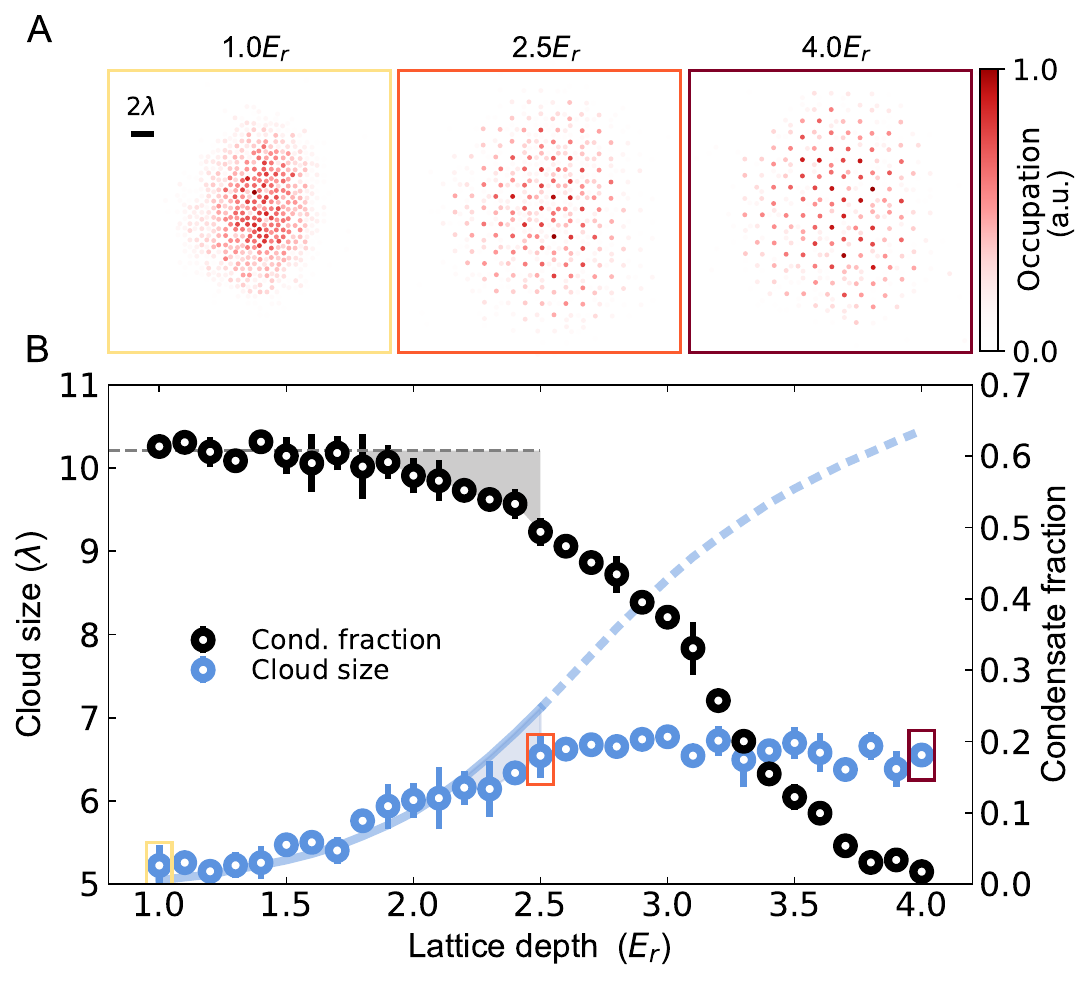}
\caption{\label{fig:SF2BG} Probing the SF to BG transition with the QGM. (A) Extracted site occupations for several lattice depths that are highlighted by three boxes in (B). (B) The real-space cloud size (root-mean-square, blue circles) increases with lattice depth, following the same trend predicted by mean-field simulation (blue solid line) until approximately $2.5\,E_r$, above which the measured cloud size saturates while the ground-state simulation keeps increasing (blue dashed line). This signals the appearance of a localized outer shell that blocks further expansion.
Black circles show the condensate fraction measured from TOF images, confirming the appearance of significant localization starting around $2.5\,E_r$. Error bars denote the standard deviation across three repetitions. 
The gray dashed line indicates the average of the first 9 experimental points for the condensate fraction.
} 
\end{figure}

Due to the overall harmonic confinement from the dipole traps, the density of atoms $n$ decreases from the cloud center to the edge. Hence the mean-field interaction ($\propto a_s n$) is strongest in the center and vanishes at the cloud edge. As a consequence, the BG is expected to appear first at the edge of the cloud and to grow inwards with increasing lattice depth~\cite{Yu2023}. This picture is consistent with the example time-of-flight (TOF) images shown in Fig.~\ref{fig:schematics}D, and the condensate fraction, i.e., the fraction of atoms in the sharp momentum peaks, shown in Fig.~\ref{fig:SF2BG}B: Up to around $2.5\,E_r>V_{\mathrm{lat},c}^0$ almost all atoms are superfluid, while for deeper lattices the condensate fraction decreases and ultimately vanishes for $V_{\mathrm{lat}}\gtrsim3.6\,E_r$, where the center of the cloud is expected to localize. 
This spatial structure of the SF to BG transition has, however, so far never been observed in real space. Here, the QGM enables us to probe this phenomenon in real space and with single-site resolution.
\\


\noindent \textbf{Quantum gas magnifier.}
In the QGM, atoms first undergo approximately a quarter-period oscillation in a strong harmonic trap with trap frequency $\omega$ that effectively swaps their position and momentum information, followed by a free expansion for a fixed time of flight $t_\mathrm{TOF}$, see Fig.~\ref{fig:schematics}B. 
By choosing the trapping period and TOF appropriately, the initial real-space density distribution can be magnified to a scale where the microscopic structure can be resolved by standard absorption imaging without a high-resolution microscope lens.
 
In the experiment, we first apply a `dephasing' stage similar to~\cite{Ronzheimer2013,Song2026,QGMa2021}, where we ramp up all horizontal lattices to $8\,E_r$ within $50\,$\textmu $\mathrm{s}$ before holding for $100\,$\textmu $\mathrm{s}$. This stage both compresses the on-site wavefunctions and dephases any coherences between lattice sites. 
It is also fast compared to the tunneling timescale~\cite{Gottlob2023} such that the occupations of all lattice sites remain approximately unchanged. We then instantaneously switch off all horizontal lattice beams whilst rapidly ramping up the dipole $\mathrm{Z}$ power within 5$\,$\textmu$\mathrm{s}$ to $3.6\,\mathrm{W}$. This increases the average horizontal trapping frequencies to $\omega/2\pi=967(2)\,\mathrm{Hz}$ and provides the main harmonic trapping potential for the magnifier. 
We use a broadband $1070\,\mathrm{nm}$ laser with a linewidth of $>2.5\,\mathrm{nm}$ (IPG Photonics, YLR-50-LP) for the $\mathrm{Z}$ dipole beam to avoid interference caused by multiple reflections from various optics.
After allowing the atoms to evolve for approximately a quarter period ($\approx256\,$\textmu$\mathrm{s}$) in this trap, all dipole traps are suddenly switched off and the atoms undergo a free-space TOF of $t_{\mathrm{TOF}}=9\,\mathrm{ms}$ before their density is imaged by absorption imaging. This process results in a magnification $M\approx\omega t_{\mathrm{TOF}}\approx55$~\cite{QGMa2021}, allowing for site-resolved imaging of the quasicrystal as shown in Fig.~\ref{fig:schematics}C. Further details of the sequence are available in the SM.

\begin{figure}[!t]
\centering
\includegraphics[width=\linewidth]{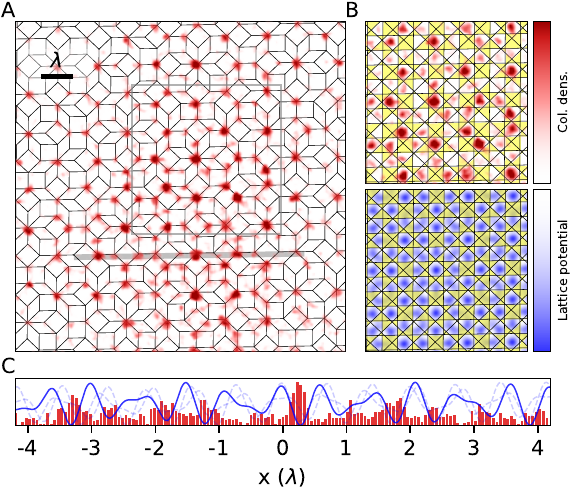}
\caption{\label{fig:QCrawimage} Reconstructing the lattice structure of the 8QC. (A) A sample image of atomic density in the 8QC at $2\,E_r$ and $10\,a_0$. The positions of the atoms coincide with the minima of the reconstructed lattice potential represented by the vertices of the Ammann-Beenker tiling. (B) Zoom into the region of interest marked by the square in (A). Upper panel shows the atomic density and lower panel the lattice potential. Black lines mark the antinodes of the four one-dimensional lattices and slice the area into a set of tiles. The yellow tiles represent areas without a lattice site, i.e., tiles without a local minimum of the potential, while each white tile hosts one lattice site. The reconstruction algorithm minimizes the atomic density on the yellow tiles by adjusting the four lattice phases. (C) Cut through the atomic density (red bars) in the gray shaded region in (A) together with the reconstructed lattice potential (blue line). Dashed lines indicate the potential resulting from a phase shift of $\pm\pi/4$ around the correct value for the $\mathrm{X}$ lattice, highlighting the sensitivity of the form of the potential to the lattice phases.} 
\end{figure}

From the site-resolved images, we can reconstruct the underlying lattice geometry. 
For periodic lattices, this is quite straightforward:
For a square lattice, for instance, there are two initially unknown lattice phases that both correspond to lattice translations (or zero-momentum phonons).
Once the lattice constants and angles are determined, only spatial shifts of the resulting grid are required to account for shot-to-shot phase drifts~\cite{Sherson2010,Yamamoto2020,Wei2023}. 
The 8QC, in contrast, has four offset phases $\phi_i$ for individual lattices that can be decomposed into phonon and phason degrees of freedom, which complicates the procedure.
The former again correspond to translations while the latter are unique to quasicrystals and correspond to rearrangements of sites and changes to their shapes~\cite{Socolar1986,Rajagopal2019}.

We extract the four lattice phases using the procedure illustrated in Fig.~\ref{fig:QCrawimage}B. 
Here, black lines mark the antinodes of the four 1D lattices and slice the plane into a set of tiles. The yellow tiles signal areas without a lattice site, while each white tile hosts exactly one lattice site, see SM for details. The reconstruction algorithm finds a set of lattice phases that minimizes the total number of atoms on yellow tiles.
Given the fitted phases, we can reconstruct the underlying lattice and map out the corresponding Ammann-Beenker tiling, which is plotted in Fig.~\ref{fig:QCrawimage}A on top of the corresponding image. The atoms are clearly concentrated on the reconstructed lattice sites. This procedure results in typical uncertainties of around 0.033 radians for the fitted phases.
Using the fitted phases, we can extract the occupation of each site by fitting the measured column densities on each site with the relevant (site-dependent) Wannier function, see SM for details. Figure~\ref{fig:SF2BG}A shows the extracted occupations for the raw images shown in Fig.~\ref{fig:schematics}C.\\

\begin{figure}[t]
\centering
\includegraphics[width=\linewidth]{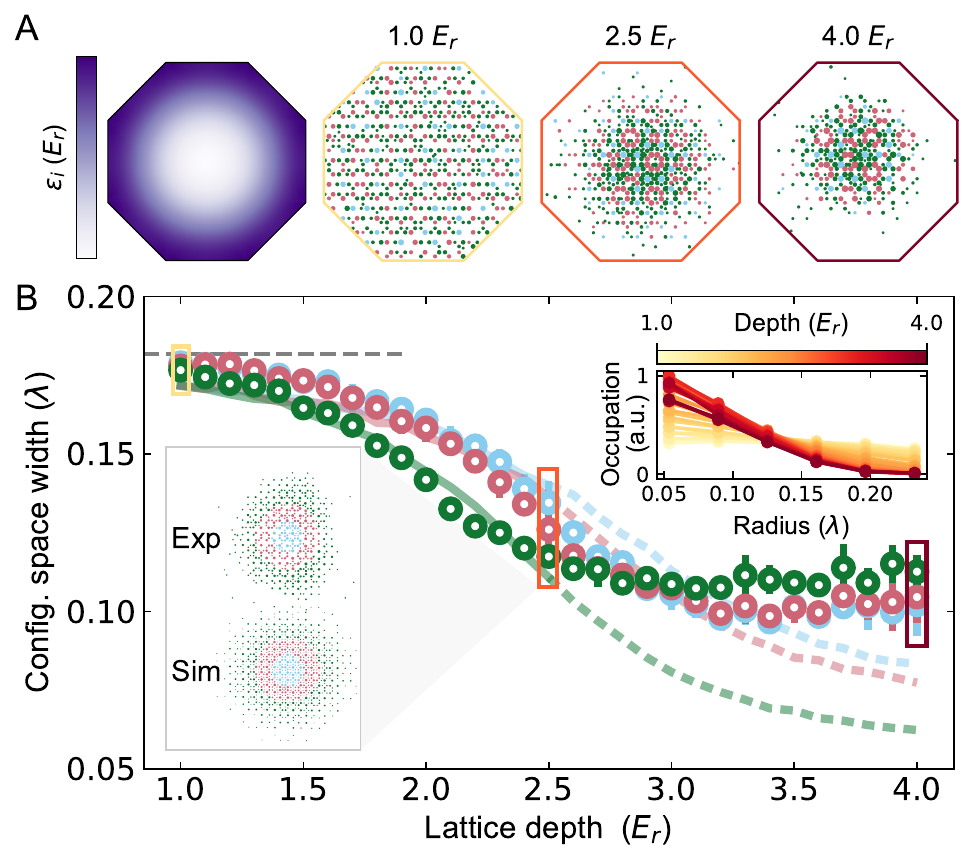}
\caption{\label{fig:SF2BG_ring} SF to BG transition in configuration space. (A) The leftmost octagon shows the on-site energy in configuration space, which increases monotonically from the center to the edge of the octagon. The others show fitted site occupations (cf.\ Fig.~\ref{fig:SF2BG}A) converted from real to configuration space. The size of the dots indicates the population while the color corresponds to the three regions defined below. (B) Left inset: Measured and simulated occupations in real space at $2.5\,E_r$, divided into three colored regions (red, green, blue). Main plot: Root-mean-square width of the distribution in configuration space shown separately for the three regions. Error bars denote the standard deviation across three repeats. For shallow lattices deep in the SF, the width approaches the value corresponding to a uniform filling of the octagon indicated by the dashed line. As the lattice depth increases, the width in configuration space decreases as atoms concentrate on the lowest-lying sites and eventually localize. This width changes first in the outer shell (green), confirming the spatial structure of the SF to BG transition. Similar to Fig.~\ref{fig:SF2BG}, these microscopic dynamics are in broad agreement with mean-field simulations (solid lines) for shallow lattices, before the localization also freezes the microscopic distribution, while the simulated ground-state width continues decreasing.
The right inset shows the azimuthal average of the occupations in configuration space. The decrease in occupations for the deepest lattices stems from increased three-body losses.}
\end{figure}

\noindent \textbf{Probing the SF to BG transition with the QGM.} 
Figure~\ref{fig:SF2BG}A directly shows that the density of occupied lattice sites differs significantly between the superfluid at low lattice depths and the Bose glass at larger $V_{\mathrm{lat}}$.
In a shallow lattice, tunneling dominates and the atoms are hence delocalized over all lattice sites. For deeper lattices, in contrast,  the spread in on-site energies increases and the tunneling decreases. This then drives the transition to the BG, where atoms become increasingly localized in the lowest-lying sites~\cite{Gautier2021} so that populated sites become sparser in real space compared to the SF phase. 

For increasing lattice depths, the overall cloud size furthermore grows compared to weak lattices, see Fig.~\ref{fig:SF2BG}B, even though atom number and trapping frequency remain broadly the same.
This is a direct consequence of the repulsive interaction in conjunction with the concentration on the deepest sites:
If the cloud size were to remain unchanged, 
the on-site occupations would increase significantly, raising the chemical potential. 
Hence, it becomes energetically favorable for the cloud to spread out in the harmonic trap, accessing more low-lying sites.

This effect is reproduced by mean-field simulations of the ground state (blue line), see SM for details. However, while the cloud
size in the simulation keeps increasing, the experimentally measured size remains constant for lattice depths above approximately $2.5\,E_r$. 
Around the same lattice depths the condensate fraction, extracted from direct TOF images (cf.\ Fig.~\ref{fig:schematics}D and \cite{Yu2023}), starts to decrease significantly, signaling the emergence of the BG in the outer shell of the cloud, where density is lowest.
Once a significant number of atoms enter the BG, which is a localized phase that cannot support mass transport, it blocks any further expansion despite the still-superfluid core and hence freezes the size of the atom cloud.\\

\noindent \textbf{SF to BG transition in configuration space.}
To further analyze the microscopic redistribution of atoms during the transition from SF to BG, we employ a \textit{configuration-space} representation~\cite{Gottlob2023}.
In the quasicrystal, which can be seen as two superimposed square lattices rotated by $45^\circ$ relative to each other, every site is different and its shape is controlled by the local displacement between the two square lattices.
Low-lying 8QC sites correspond to almost coinciding minima of the two square lattices, while larger local displacements result in shallower potential minima giving rise to high-lying 8QC sites. 

This direct correspondence between 8QC sites and the two square lattices leads to a configuration-space picture, where sites are labeled not by their real-space position, but rather by the corresponding local displacement vector between the two square lattices. Due to the periodicity of the square lattices and the eight-fold rotational symmetry of the quasicrystal, all sites of the 8QC lie in a finite-area octagon within this configuration space. 
This octagon is a useful tool for analyzing the properties of the 8QC in the thermodynamic limit~\cite{Gottlob2023,Gottlob2025,Gottlob2026}, in a somewhat related spirit to the Brillouin zone for periodic systems. 
It is worth emphasizing, however, that configuration space is not a reciprocal space and its coordinates have units of length instead of momentum~\cite{Gottlob2023}.

The site with the lowest on-site energy lies in the center of the octagon, where the local displacement vanishes such that the minima of the two square lattices coincide, and the on-site energies increase monotonically towards the edges of the octagon, see left panel of Fig.~\ref{fig:SF2BG_ring}A.
The remaining panels show the extracted populations in configuration space across the SF to BG transition.
For shallow lattices deep in the SF phase, the spread in on-site energies is small compared to tunneling and the atoms are distributed approximately uniformly over the octagon. Deep in the BG, on the other hand, the atoms concentrate around the low-energy sites close to the center of the octagon. 
Consequently, the root-mean-square width in configuration space decreases significantly as the system approaches the BG.

To investigate the spatial structure due to the harmonic trap, we divide the cloud into three rings (colors, see left inset in Fig.~\ref{fig:SF2BG_ring}B) and analyze them separately.
The observed configuration-space width decreases first in the outer ring (green), directly confirming that it enters the BG first, followed by the middle (red) and inner rings (blue).
In all three rings the measured configuration-space width stops decreasing and saturates at very similar values. For the outermost ring, this freezing-out happens around $2.5\,E_r$, i.e., at the depth where the real-space size also saturates, signaling the transition into the BG.

While the widths for weak lattices are in good agreement with mean-field ground-state simulations (solid lines), they deviate as soon as the rings localize. The experimental widths saturate, but the simulated ground-state widths continue decreasing (dashed lines). Furthermore, the experimentally observed saturated width is significantly above the values expected even for denser homogeneous systems, see Fig.~\ref{fig:num_sim} in the SM.
This directly demonstrates that the BG cannot adiabatically follow changes in the Hamiltonian~\cite{Yu2023}, and the localized system stops being close to the ground state. 

Taken together, all observations paint a consistent picture: The localized BG not only blocks global mass transport, but also effectively freezes the local site occupations, leading to fixed widths on the octagon.
\\

\noindent \textbf{Conclusion and outlook.}
We have experimentally implemented a quantum gas magnifier for a 2D optical quasicrystal that provides access to the density distribution at the single-site level and allows us to fully reconstruct the lattice geometry. Mapping the site occupations into configuration space reveals how atoms redistribute according to their local environment and on-site energy.
Using the magnifier, we have observed the SF to BG phase transition in real space and found that the BG forms first at the low-density edge of the cloud, as expected from the density dependence of the transition. Once formed, the localized BG not only suppresses global mass transport but also freezes the local site occupations in a configuration
distinct from the ground state. 

This blocking of local density evolution is consistent with non-ergodic behavior and makes the BG a prime candidate for studying many-body localization (MBL) in 2D. Quasicrystals are a particularly promising setting for such studies, as they host no rare regions of weak disorder that could seed thermalizing avalanches~\cite{Crowley2022,Agrawal2022, Szab2020}.
Combined with a digital micromirror device to imprint well-defined initial density patterns, the QGM will enable the investigation of relaxation dynamics of, e.g., charge density waves in the 8QC.

More generally, the QGM is a powerful tool to probe non-equilibrium dynamics in quasiperiodic systems with single-site resolution, for example the response to quantum quenches, transport, or topological pumping in quasicrystals~\cite{Kraus2012,Gottlob2025}.
Finally, the scheme can be extended to the strongly interacting regime, where a Mott insulator is expected~\cite{Yao2020,Gautier2021}. Combining it with fluorescence~\cite{FermionicQGM} or Faraday imaging~\cite{Yamamoto2017} of an individual layer of the quasi-2D 8QC would further provide single-atom sensitivity without parity projection.

\let\oldaddcontentsline\addcontentsline
\renewcommand{\addcontentsline}[3]{}

\bibliography{magnifier.bib}
\let\addcontentsline\oldaddcontentsline

\smallskip
\textbf{Acknowledgments}
We thank K. Viebahn, M. Sbroscia, E. Carter, J.-C. Yu, S. Bhave, B. Song and D. Groeters for their contributions to developing the experimental setup; E. Gottlob, C. Weitenberg and D. Weld for helpful discussions; and Z. Hadzibabic and his lab for lending us their broadband laser. 
We also thank S. Howarth and L. Evans for their proof reading of this manuscript.
This work was partly funded by the European Commission ERC Starting Grant QUASICRYSTAL,EPSRC Frontier
Grant EP/X032795/1, the EPSRC Grant EP/R044627/1 and Programme Grants DesOEQ(EP/P009565/1) and QQQS (EP/Y01510X/1) as well as the EPSRC QT Hub for Quantum Computing via Integrated and Interconnected Implementations (QCi3) (EP/Z53318X/1).

\setcounter{figure}{0}
\renewcommand{\thefigure}{S\arabic{figure}}
\setcounter{equation}{0}
\renewcommand{\theequation}{S\arabic{equation}}
\setcounter{table}{0}
\renewcommand{\thetable}{S\arabic{table}}

\renewcommand{\thesection}{\arabic{section}}
\clearpage

\onecolumngrid

\begin{center}
	\textbf{\large SUPPLEMENTARY MATERIALS}
\end{center}
\normalsize

\tableofcontents
\newpage
\twocolumngrid

\section{Experimental sequences}
\label{sec:sequence}
\begin{figure}[!th]
    \centering
    \includegraphics[width=\linewidth]{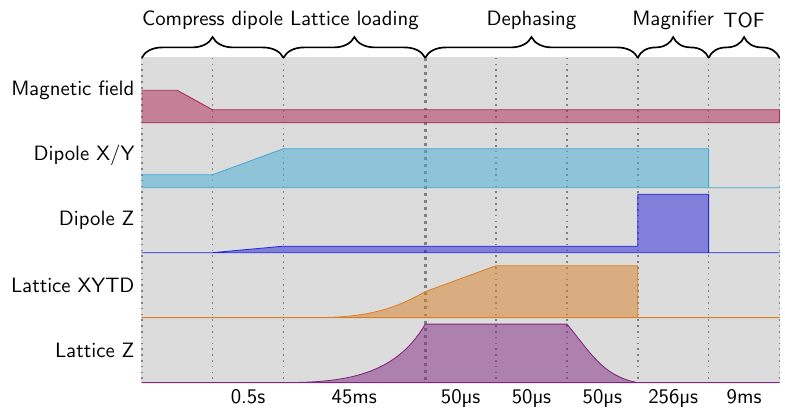}
    \caption{Experimental sequence for probing the SF to BG phase transition with a quantum gas magnifier. Axes are not to scale.}
    \label{fig:sequence}
\end{figure}

The experiment starts from an almost pure BEC of $^{39}\mathrm{K}$ containing around $2\times 10^5$ atoms held in a horizontal crossed-beam dipole trap together with a vertical dipole $\mathrm{Z}$ beam. We then exponentially ramp up the four horizontal lattices to the target lattice depth  in $45\,\mathrm{ms}$ with a time constant of $10\,\mathrm{ms}$ as shown in Fig.~\ref{fig:sequence}. The vertical $\mathrm{Z}$ lattice is simultaneously ramped to a fixed depth of $20\,E_r$ to form a stack of isolated 2D layers. 

The magnifier sequence starts by ramping up the horizontal lattices to $8\,E_r$ in $50\,$\textmu$\mathrm{s}$ followed by a hold time of $100\,$\textmu$\mathrm{s}$. This dephasing stage effectively localizes all atoms to individual sites by dephasing any inter-site coherences~\cite{Ronzheimer2013,Song2026}. At the same time it also compresses the on-site wavefunctions and hence the on-site density distribution.  During the final $50\,$\textmu$\mathrm{s}$, lattice $\mathrm{Z}$ is ramped down to zero. This band mapping ensures that along the vertical direction only momenta in the first Brillouin zone are occupied, thereby avoiding occupation of higher momenta that would be out of focus after TOF. Finally, we switch off the horizontal lattice beams quickly ($\sim1\,$\textmu$\mathrm{s}$) and apply the magnifier pulse by ramping up dipole $\mathrm{Z}$ within $5\,$\textmu$\mathrm{s}$ and holding it for approximately a quarter period evolution in the dipole trap ($\approx256\,$\textmu$\mathrm{s}$).
We then switch off all dipole beams and let the atoms expand freely for a TOF of $9\,\mathrm{ms}$. Finally, we perform absorption imaging of the magnified atom cloud.

\section{Stretched-state imaging scheme for ${}^{39}\mathrm{K}$}
During the experiment, the atoms are in the $\ket{F=1,m_F=1}$ state, which, at the used magnetic field of $363.8\,\mathrm{G}$, has a scattering length of $10\,a_0$. In the $I,J$ basis and at the given magnetic field, this state consists predominantly of the $\ket{ m_J=-1/2,m_I=3/2}$ state. 

We implement a stretched-state imaging scheme~\cite{Hans2021} on the $D_2$ line that addresses the closed transition from $\ket{m_J=1/2,m_I=3/2}$ to $\ket{ m_{J^\prime}=3/2,m_{I^\prime}=3/2}$ and hence avoids any optical pumping during the imaging pulse. It starts by optically pumping the atoms from the $\ket{ m_J=-1/2,m_I=3/2}$ state to the $\ket{ m_J=1/2,m_I=3/2}$ state using a $\pi$-polarized pumping beam addressing the transition from $\ket{ m_J=-1/2,m_I=3/2}$ to $\ket{ m_{J^\prime}= -1/2,m_{I^\prime}=3/2}$. A circularly polarized imaging pulse on the closed stretched-state transition is then applied along the vertical ($\mathrm{Z}$) direction to probe the atoms. The imaging pulse intensity is $I/I_{\mathrm{sat}}\sim6$, where $I_{\mathrm{sat}}$ is the saturation intensity of the addressed transition.
The pulse is $10\,$\textmu$\mathrm{s}$ long and the duration of the optical pumping pulse is $3\,$\textmu$\mathrm{s}$.

This absorption frame (image) is followed by a reference frame containing an identical imaging pulse but without the atoms. We finally take two dark frames where no imaging light is present that are subtracted from the absorption and reference frames, respectively. In one of these we reproduce the leakage light reaching the camera from lattice Z and dipole Z during the initial part of the absorption-frame exposure. From the subtracted frames we calculate the column density distribution of the atoms using the Beer-Lambert law corrected for saturation effects~\cite{Reinaudi2007,Reeve2025}.%

\section{Fringe removal}
\begin{figure}[!t]
    \centering
    \includegraphics[width=\linewidth]{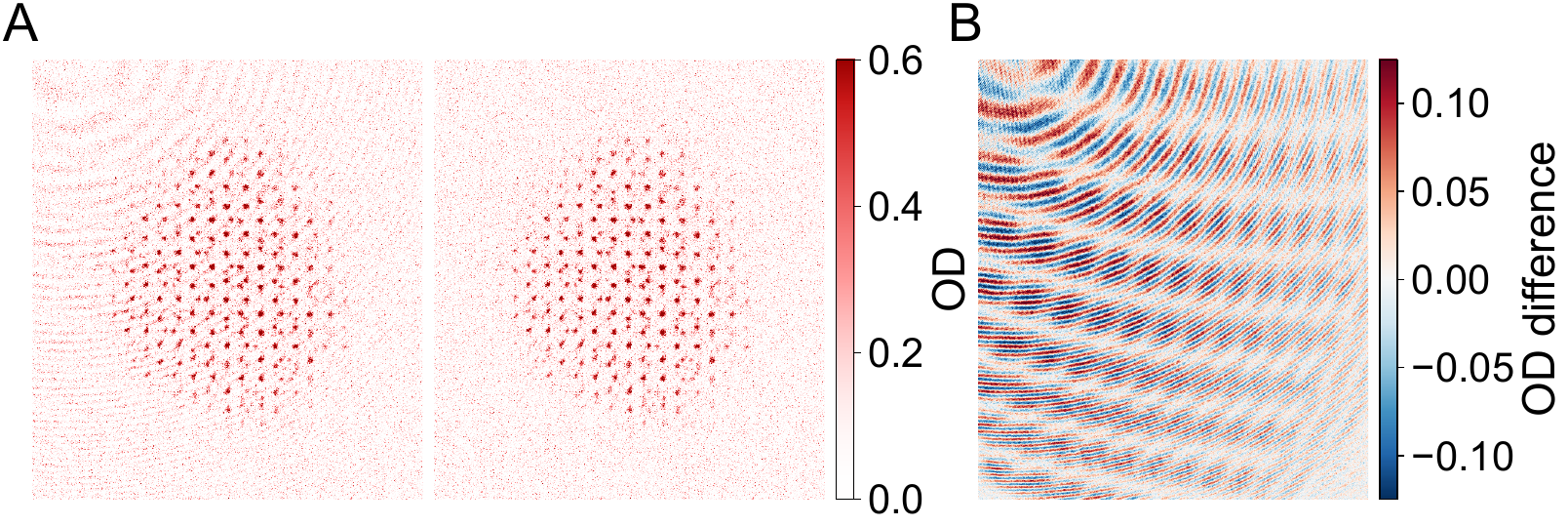}
    \caption{Fringe removal procedure. (A) Comparison between OD frames without (left) and with (right) fringe removal. (B) Difference between the two OD frames in (A), highlighting the suppressed fringes. }
    \label{fig:fringe}
\end{figure}

In the absorption and reference frames taken as part of the imaging process, diffraction from dust and interference effects from the surfaces of optics (such as Newton's rings) can lead to patterns of fringes appearing in the frame. These fringes are to a large degree canceled out in the subsequent calculation of the column density as they appear in both the reference and absorption frames. However, mechanical vibrations can cause slight shifts in some of these fringes between the two frames which then show up in the final image, see left panel of Fig.~\ref{fig:fringe}A. Therefore, we apply a fringe removal method based on a principal-component analysis (PCA) to eliminate these~\cite{Ockeloen2010,Song2020,Ness2020,Xiong2020}.
In short, we use the principal components of the fringe patterns to generate for each shot an ideal reference frame whose fringes cancel out those in the absorption frame.

We choose a region of interest (ROI) that covers both the atoms and the fringes around them on the reference frame. Then, we flatten the 2D array within this ROI for each reference frame and stack them to form a matrix
\begin{align}
    X = \begin{bmatrix} \mathbf{r}_1^T \\ \mathbf{r}_2^T \\ \vdots \\ \mathbf{r}_{Q}^T\end{bmatrix}\in\mathbb{R}^{Q\times P},
\end{align}
where $\mathbf{r}_j$ is the flattened reference frame for the $j^{\text{th}}$ image, $Q$ the number of images and $P$ the number of pixels in the ROI. 
In principle, we could perform a singular value decomposition (SVD) directly on $X$ to extract the right-singular vectors $\{\mathbf{v}_k\}$, but to reduce computational cost we instead build an intermediate Gram matrix $G$ from $X$:
\begin{align}
    G = XX^T\in\mathbb{R}^{Q\times Q}
\end{align}
and diagonalize it to find its eigenvectors $\mathbf{u}_k$ and eigenvalues $\lambda_k$. $X$ can be written as its singular value decomposition (SVD) $X=U\Sigma V^T$ where $U$ and $V$ are unitary whilst $\Sigma$ is diagonal and has entries $\sigma_k$: thus $G=U\Sigma\Sigma^TU^T$ and $\lambda_k=\sigma_k^2$. We then find the right-singular vectors corresponding to the 32 largest $\lambda_k$ (which we label with $k=1,2,\dots,32$):
\begin{align}
    \mathbf{v}_k=\frac{X^T \mathbf{u}_k}{\sigma_k},\;k=1,2,\dots,32.
\end{align}

Given these vectors, we can move on to generating an optimized reference frame that cancels out the fringes on the absorption frame. 
To do this, we determine the amplitudes of these components by solving the following optimization problem for the $j^{\text{th}}$ shot:
\begin{equation}
\mathbf{c}^{\text{opt}}_j = \argmin_{\mathbf{c}}\sum_{i\in S}\left|a_{j,i}-r_{j,i}-\sum_{k=1}^{32}c_k v_{k,i}\right|^2 + \alpha ||\mathbf{c}||^2,
\label{eq:pca_opt}
\end{equation}
where $\mathbf{c}=(c_1,c_2,\cdots, c_{32})$ are the amplitudes for each PCA component (with optimized values $\mathbf{c}^{\text{opt}}_j$), $S$ is the part of the ROI outside the atom cloud region, and $\mathbf{a}_{j,\,i}$ and $\mathbf{r}_{j,\,i}$ are the counts for the $i^{\text{th}}$ pixel in the absorption and reference frames after subtracting the dark frames. 
We also introduce a regularization term $\alpha=0.01N_p$ (with $N_p$ the number of pixels in $S$) to prevent large amplitudes which may modify the counts in the region with atoms beyond correcting for fringes.
Finally, we find the optimized reference frame for this image:
\begin{align}
    \mathbf{r}_j^{\text{opt}} = \sum_{k=1}^{32}c^{\text{opt}}_{j,k} \mathbf{v}_k + \mathbf{r}_j
\end{align}
and use it to calculate the column density.

\section{Magnifier trap}\label{sec:trap}
\subsection{Trap frequency}\label{sec:trapFreq}
\begin{figure*}[!t]
    \centering
    \includegraphics[width=\linewidth]{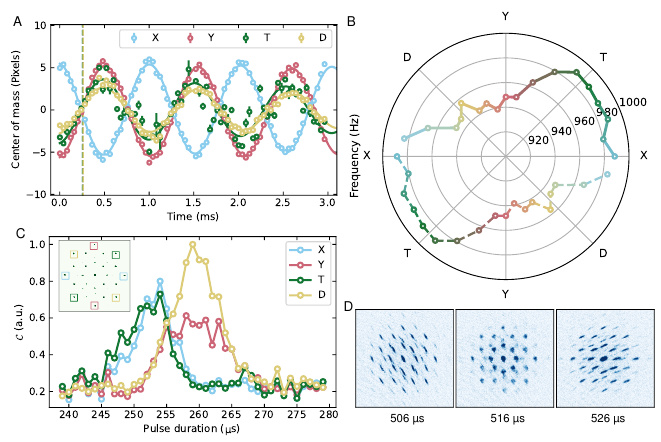}
    \caption{Astigmatism of the magnifier trap. (A) Dipole (sloshing) oscillations in the magnifier trap. Circles denote measured in situ positions along the four lattice directions, solid lines are damped sinusoidal fits to extract the frequencies. 
    Vertical dashed lines mark the $T/4$ pulse durations based on the measured trap frequencies. (B) Trap frequencies along various directions in the horizontal plane as extracted from breathing-mode oscillations. The principal axis lies between the $\mathrm{X}$ and $\mathrm{T}$ directions. (C) Relative intensity $\mathcal{C}$ of the first-order reciprocal lattice peaks (marked in boxes of the inset) for varying magnifier pulse durations in the vicinity of $T/4$. The slight anisotropy of the trap leads to an effective astigmatism of the magnifier such that the ideal pulse duration differs slightly between directions. (D) The astigmatism can easily be seen from images taken with a $T/2$ pulse duration that should reproduce the momentum-space distribution. Left panel: $T/2-10\,$\textmu$\mathrm{s}$; middle: $T/2$; right: $T/2+10\,$\textmu$\mathrm{s}$.}
    \label{fig:trapfreq}
\end{figure*}

To calibrate the trapping frequency of the dipole $\mathrm{Z}$ beam used in the magnifier, we excite sloshing (dipole) oscillations of the atoms in the trap. For this purpose, we misalign one lattice beam, block the corresponding retro-reflected beam, and ramp up this lattice beam to $10\,E_r$ in $45\,\mathrm{ms}$ to displace the atomic cloud from the center of the dipole beams with $0.01\,W$ dipole $\mathrm{Z}$. We then suddenly switch off this lattice beam while increasing dipole $\mathrm{Z}$ to the target value of $3.6\,W$ for the magnifier to induce a sloshing motion in the dipole trap. We measure this oscillation by imaging in-situ after variable holding times and extract the frequency using damped sinusoidal fits as shown in Fig.~\ref{fig:trapfreq}A. 
We check the trapping frequencies along all four lattice directions. 
To measure the trapping frequencies along the $\mathrm{X}$ and $\mathrm{Y}$ directions we displace the cloud with lattice $\mathrm{T}$ and for the $\mathrm{T}$ and $\mathrm{D}$ directions we use lattice $\mathrm{X}$. We find a variation across the four directions of around $1.5\%$, see Table \ref{tab:trapfreq}.

To further map out this anisotropy of the magnifier trap, we excite the breathing mode by quickly increasing the power in the dipole $\mathrm{Z}$ beam. We then monitor the oscillation of the in-situ cloud size as a function of hold time along arbitrary azimuthal angles and plot the extracted frequency in Fig.~\ref{fig:trapfreq}B.   
Note that due to interactions, the frequency of the breathing mode can in principle differ from the trap frequency. Nevertheless, the mapped anisotropy of the trap should be correct. 

\begin{table}[h]
	\centering
	\begin{tabular}{ccccc}
	\hline
	\hline
		Directions & $\mathrm{X}$ & $\mathrm{Y}$ &$\mathrm{T}$& $\mathrm{D}$\\
		\hline
		$\omega/2\pi$ ($\mathrm{Hz}$) & $979(2)$ & $956(2)$& $978(8)$& $952(5)$  \\
		$T/4$ (\textmu $\mathrm{s}$) & $255$ & $262$ & $256$ & $263$\\
		\hline
        $t_{\mathrm{ho}}$ used in experiments (\textmu $\mathrm{s}$)& &\multicolumn{2}{c}{256} &\\
        \hline
		
	\end{tabular}
	\caption{Trapping frequencies measured from the sloshing mode oscillation. The corresponding $T/4$ pulse durations are directly derived from the trapping frequency.}
	\label{tab:trapfreq}
\end{table}

\subsection{Magnifier pulse duration}
The time of flight in our experiments is $t_{\mathrm{TOF}}=9\,\mathrm{ms}$, which is close to the far-field regime but still finite, such that for a magnifier pulse duration of exactly $t_{\mathrm{ho}}=T/4$, the initial momentum mixes into the final position. This can be avoided by slightly
increasing the pulse duration to fulfill the focusing condition~\cite{QGMa2021}:
\begin{equation}
    \label{eq:foucous_cond}
    \arctan{(\omega t_{\mathrm{TOF}})}+\omega t_{\mathrm{ho}}=l\pi,
\end{equation}
where $l$ is an integer and we choose $l=1$.
For an average trapping frequency of $\omega/2\pi=967\,\mathrm{Hz}$, this results in an optimal pulse time of $t_{\mathrm{ho}}^\mathrm{opt}=261.5\,$\textmu$\mathrm{s}$, slightly longer than a quarter period of  $T/4=258.5\,$\textmu$\mathrm{s}$.

In practice, we first measure the trapping frequency of the magnifier trap by observing the sloshing mode (Fig.~\ref{fig:trapfreq}A) and then fine-tune the pulse duration $t_{\mathrm{ho}}$ around $T/4$ to maximize the intensity of the first-order reciprocal lattice peaks in the Fourier transforms of the QGM images~\cite{QGMa2021}. 
We define the relative intensity $\mathcal{C}$ as the integrated strength of the peaks around the first-order reciprocal lattice vectors in the Fourier transform of the measured densities, see inset in
Fig.~\ref{fig:trapfreq}C. The main panel shows $\mathcal{C}$ for the four lattice directions as a function of magnifier pulse duration $t_{\mathrm{ho}}$. 
It again confirms the anisotropy of the magnifier trap, which induces a matter-wave astigmatism that compromises the ultimate resolution of the magnifier. We choose the mean of the optimal durations along the four principal directions, which is $256\,$\textmu$\mathrm{s}$ and is slightly shorter than the prediction from the trapping frequency. This discrepancy could be attributed to interaction effects~\cite{Brggenjrgen2024}.
We note that, despite the small astigmatism, the resolution is more than sufficient to resolve the 8QC at the single-site level.

\subsection{Anharmonicity of the dipole trap}
\begin{figure}[!t]
    \centering
    \includegraphics[width=\linewidth]{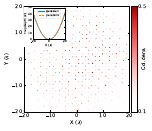}
    \caption{Anharmonicity of the magnifier trap. The cloud size of the 8QC can be controlled by the trapping frequency of the dipole trap. When the trapping frequency is small, the cloud size is large enough to reveal the anharmonicity of the magnifier beam, where the outer part has a longer focusing time than the center. This is especially visible along the $\mathrm{D}$ direction due to the aforementioned astigmatism. For this test, we turn off the lattice $\mathrm{Z}$ while the horizontal lattice depth is $3\,E_r$, and use a scattering length of $8.8a_0$. Inset shows the comparison between a Gaussian beam and its parabolic approximation.}
    \label{fig:trapaharmo}
\end{figure}

The working principle of the magnifier relies on the trap being harmonic. In the experiment, however, the dipole trap has a Gaussian profile and the parabolic approximation is valid only in the central part of the beam. For large clouds, the outermost sites will hence be affected by aberrations induced by the anharmonicity~\cite{QGMa2021}. 
To demonstrate this, we use a lower trap frequency during the initial lattice loading, resulting in a larger cloud.
Even though the resulting Thomas-Fermi radius of the cloud (around $15\,$\textmu$\mathrm{m}$) is still significantly below the dipole $\mathrm{Z}$ waist of $50\,$\textmu $\mathrm{m}$, the deviation from a purely harmonic potential is already visible in the inset of Fig.~\ref{fig:trapaharmo}.
Atoms near the cloud edge thus see a lower effective trapping frequency and hence would require a longer magnifier pulse. This is visible in the lower right corner of the cloud, where the peaks are significantly elongated along the radial direction.
There is an interplay between this defocusing and the aforementioned astigmatism, leading to  different behaviors along different directions. We note that both effects could in principle be corrected for in post-processing, once the trapping potential is sufficiently well known.

\section{Configuration space}
The 8QC in Eq.~\ref{eq:QC} is created by superimposing four 1D lattices in the horizontal plane at angles of $45^{\circ}$ to each other. It can equally be decomposed into two square lattices, again at $45^{\circ}$ relative to each other, that we label as the $\mathrm{XY}$ and $\mathrm{TD}$ lattices. 
Since $1$ and $1/\sqrt{2}=\cos(45^{\circ})$ are incommensurate, the sum is a quasiperiodic potential that never repeats.
For every site in the 8QC, the shape of the local potential, and hence the resulting Wannier function and all Hamiltonian parameters such as the on-site energy, are different and depend on the relative displacement between the $\mathrm{XY}$ and $\mathrm{TD}$ lattices at the given site~\cite{Gottlob2023}. Specifically, for an 8QC site at $(x,y)$, the associated displacement $\mathbf{\Phi} (x,y)$ between the two square lattices is defined as 
\[\mathbf{\Phi} (x,y)=\mathbf{\Phi}_{\mathrm{XY}} (x,y)-\mathbf{\Phi}_{\mathrm{TD}} (x,y).\]
Here, $\mathbf{\Phi}_{\mathrm{XY}}(x,y)$ ($\mathbf{\Phi}_{\mathrm{TD}}(x,y)$) denotes the vector connecting the closest minimum of lattice $\mathrm{XY}$ ($\mathrm{TD}$) to the site at $(x,y)$~\cite{Gottlob2023}:
\begin{equation}
\begin{split}
    \mathbf{\Phi}_{\mathrm{XY}}(x,y)&=[(x+\frac{\phi_1}{k}) \mod d]\mathbf{e}_{\mathrm{X}}\\
&+[(y+\frac{\phi_2}{k}) \mod d]\mathbf{e}_{\mathrm{Y}},\\
\end{split}
\label{phi_xy}
\end{equation}
\begin{equation}
\begin{split}
    \mathbf{\Phi}_{\mathrm{TD}}(x,y)&=[(\frac{x+y}{\sqrt{2}}+\frac{\phi_3}{k}) \mod d]\mathbf{e}_{\mathrm{T}}\\
&+[(\frac{x-y}{\sqrt{2}}+\frac{\phi_4}{k}) \mod d]\mathbf{e}_{\mathrm{D}} 
\end{split}
\label{phi_td}
\end{equation}
Here $d=\lambda_{\mathrm{lat}}/2$ is the lattice spacing of the square lattices and the modulus operation reflects the periodicity of the square lattices. The $\mathbf{e}_i$ denote the unit vectors along the four directions, $i \in \{\mathrm{X,Y,T,D}\}$. 

The mapping $(x,y) \rightarrow \mathbf{\Phi} (x,y)$ is not limited to lattice sites but can be applied to every point in the plane; the resulting set of displacements $\mathbf{\Phi} (x,y)$ is called \textit{configuration space}. 
The map of all lattice sites of the infinite 8QC under the above mapping forms a compact octagon $\Omega$ of  inscribed radius $d/2$ within this configuration space due to the periodicity of the square lattices. As shown in \cite{Gottlob2023}, all Hamiltonian parameters are smooth functions on the octagon, and the on-site energy increases monotonically with the distance from the center of the octagon.

\section{Lattice reconstruction}\label{SM:reconst}
The configuration space presented above is directly connected to the white and yellow tiles shown in Fig.~\ref{fig:QCrawimage}B: By construction, every lattice site (white tile) corresponds to a point inside the octagon, while the yellow tiles correspond to points outside of the octagon that therefore do not contain lattice sites.
Minimizing the number of atoms on the yellow tiles,
\begin{equation}
    N_o=\sum_{\Phi_j(p)\notin\Omega} {\rm OD}_j,
    \label{eq:cost}
\end{equation}
hence directly leads to the set $p=\{\phi_{i}\}$ of lattice phases $\phi_i$ that produces the optimal lattice. Here, $\Phi_j$ is the configuration-space coordinate of the $j$-th pixel on the image, ${\rm OD}_j$ is the measured column density on that pixel, and $\Omega$ denotes the configuration-space octagon. 

We employ an optimization algorithm based on the cross-entropy method~\cite{deBoer2005}.
We start with 4,096 random sets of lattice offset phases drawn uniformly from the range $\phi_i\in [-\pi/2,\pi/2)$ and evaluate $N_o$ for each of them. We then select the best $15\%$ of candidates (elite candidates), i.e., those with the lowest $N_o$, build a factorized Gaussian from their means and standard deviations, and sample the next batch of 4,096 candidates from it. This process converges in fewer than 30 iterations.

Imperfections in the matter-waves optics, such as the astigmatism detailed in Sec.~\ref{sec:trap}, result in a slightly distorted final image which complicates the fitting. 
To account for these distortions, we transform the image using an affine transformation that captures scaling, shear and rotation. Note that translations are not included here as they are absorbed into the lattice phases, leaving us with only four free parameters.
We parametrize the transformations as a linear combination of four orthonormal transformations

\begin{align}
    M_{\mathrm{aff}} = & a\cdot \frac{1}{\sqrt{2}}\begin{pmatrix} 1 & 0 \\ 0 & 1\end{pmatrix} + b\cdot \frac{1}{\sqrt{2}}\begin{pmatrix} 0 & -1 \\ 1 & 0\end{pmatrix} \notag \\ & + c\cdot \frac{1}{\sqrt{2}}\begin{pmatrix}
        1 & 0 \\ 0 & -1 
    \end{pmatrix} + d\cdot \frac{1}{\sqrt{2}}\begin{pmatrix}0 & 1 \\ 1 & 0 \end{pmatrix},
\end{align} 
with the four matrices being the generators of scaling, rotation, anisotropic scaling, and symmetric shear. Our optimization problem \eqref{eq:cost} is thus first extended to
\begin{equation}
    \min_{p=\{a,b,c,d,\phi_{i}\}}\sum_{\Phi_j(p)\notin\Omega} {\rm OD}_j.\label{eq:8fit}
\end{equation}

\begin{figure}[!t]
    \centering
    \includegraphics[width=\linewidth]{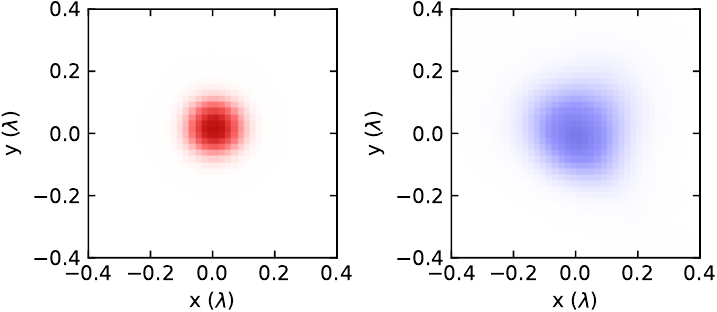}
    \caption{Comparing ideal and measured single-site density distributions. (Left) Absolute value squared of the calculated Wannier function corresponding to the center of the octagon for a lattice depth of $8\,E_r$ before convolving it with the point spread function. (Right) Experimentally measured density profile of the corresponding site. The slight deviation of the experimental density profile from cylindrical symmetry is attributed to the astigmatism of the magnifier pulse.}
    \label{fig:psf}
\end{figure}

\begin{figure*}[!t]
    \centering
    \includegraphics[width=\linewidth]{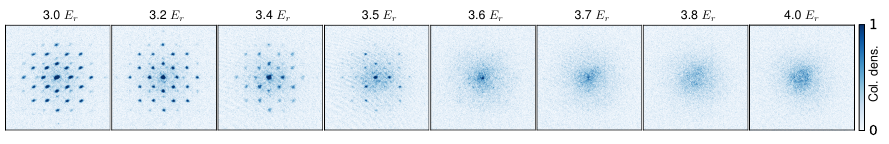}
    \caption{SF to BG transition at the trap center observed via TOF imaging at varying lattice depths around the transition point. Following~\cite{Yu2023}, we extract the critical lattice depth at the center of the cloud as the depth at which the central sharp momentum peak entirely disappears, leading to  $\approx3.6\,E_r$. Compared to previous work~\cite{Yu2023}, the observed critical lattice depth is slightly higher as we use higher densities and have also omitted a final holding time that likely contributed to entropy transport across the phase boundary~\cite{Song2026}.}
    \label{fig:TOF_tran}
\end{figure*}

We expect this affine transformation to be constant across all experimental images and hence first fit every picture according to Eq.~\ref{eq:8fit}, using the same cross-entropy method described above, before averaging each affine parameter $(a,b,c,d)$ across all shots.  
After accounting for the transpose and flip of the image introduced by our imaging and data recording systems, the reconstructed $M_{\rm aff}$ becomes: 
\begin{equation}
M^*_{\mathrm{aff}}=\begin{pmatrix} 0.980\pm 0.003 & -0.006\pm 0.003 \\ -0.017\pm 0.003 & 1.020\pm 0.003\end{pmatrix}
\label{eq:AMatrix}
\end{equation}
The small uncertainties demonstrate that the imaging imperfections are indeed stable. We can therefore fix the affine transformation matrix $M_{\mathrm{aff}}$, and redo the fitting using only the lattice offset phases $\phi_i$ as free parameters. This results in typical fit uncertainties for the phases of about $0.033$ rad. From the fitted affine transformation, we can extract the matter-wave magnification $M_{\rm exp}\approx 53$  of the QGM, which agrees well with the expected result of $M\approx\omega t_{\rm TOF}\approx55$.

\subsection{Extracting populations}
In contrast to typical quantum gas microscopes, where light-induced pairwise losses occur during the imaging \cite{Bakr2009, Sherson2010}, the magnifier directly probes the full population on each lattice site, integrated along the line of sight. In order to extract these populations, we start from the Wannier functions calculated for $8\,E_r$ of our quasicrystal, i.e., the lattice depth at the end of the dephasing stage, see Sec.~\ref{sec:sequence}. We make use of the smoothness in configuration space to interpolate between a finite set of pre-computed Wannier functions~\cite{Gottlob2023} and finally convolve the absolute value squared of each Wannier function with a Gaussian point-spread function (PSF) that models the aberrations of both the optical imaging system and the magnifier process itself.
We then fit the measured densities on each site with the resulting functions and extract the occupations from the fitted amplitudes.

In order to determine the optimal width of the Gaussian PSF, we took 100 images under identical conditions ($4\,E_r$, boosted to $8\,E_r$), selected in each of them the peaks corresponding to sites within $\approx0.03\,\lambda_{\mathrm{lat}}$ of the center of the octagon, and average them, see Fig.~\ref{fig:psf}. We similarly calculated 32 Wannier functions across this central area of the octagon, averaged their absolute values squared, and convolved the average with a Gaussian of width $w$.
We then fitted the average experimental peak with the calculated one and minimized the fit residual over $w$. The resulting fitted PSF width after matter-wave magnification is $2.2$ pixels, corresponding to around $0.13\,\lambda_{\mathrm{lat}}$ in situ.

\section{Ammann-Beenker tiling generation}
\begin{figure}[!t]
    \centering
    \includegraphics[width=\linewidth]{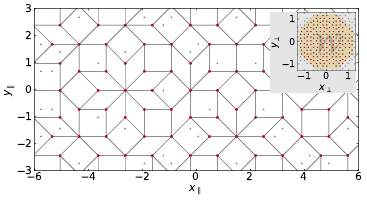}
    \caption{Ammann-Beenker tiling generated by the cut-and-project method described in the text. The inset shows perpendicular space and the yellow octagon is the acceptance window $\mathcal{W}$. To illustrate its effect we also add some points outside the acceptance window (gray points) and their corresponding coordinates in the parallel space (gray points), which are not part of the Ammann-Beenker tiling. These gray points outside the $\mathcal{W}$ locate in those white tiles.}
    \label{fig:ABT}
\end{figure}

The 2D quasiperiodic Ammann-Beenker tiling ($AB$) is computed using the cut-and-project algorithm~\cite{Grimm1999,Baake1999}. The procedure starts from a 4-dimensional (4D) hypercubic lattice $\mathbb{Z}^4$,
where any point in the lattice can be written as $(x_1,x_2,x_3,x_4)$ with $x_i\in \mathbb{Z}$. Then we rotate the points across two mutually orthogonal 2D subspaces~\cite{Jagannathan2024} to partition the 4D coordinates into two pairs: 
\begin{equation}
    \begin{pmatrix}
        x_{\parallel}\\
        y_{\parallel}\\
        x_{\perp}\\
        y_{\perp}
    \end{pmatrix}=M_{\mathrm{AB}}
        \begin{pmatrix}
        x_1\\
        x_2\\
        x_3\\
        x_4
    \end{pmatrix}
\end{equation}
Here $M_{\mathrm{AB}}$ denotes the associated isoclinic double rotation matrix:
\begin{equation}
    M_{\mathrm{AB}}=\frac{1}{\sqrt{2}}
\begin{pmatrix}
\sqrt{2} & 0 & 1 & 1\\
0 &\sqrt{2} & -1 & 1\\
-\sqrt{2} & 0 & 1 & 1\\
0 &\sqrt{2} & 1 & -1
\end{pmatrix}
\end{equation}
The first two indices $(x_\parallel,y_\parallel)$ are defined as parallel (physical) space and the last two $(x_\perp,y_\perp)$ as perpendicular space. Projecting all points in $\mathbb{Z}^4$ into either of these 2D spaces would result in dense sets. To select (`cut') the points corresponding to the vertices of the $AB$ tiling, we require that their perpendicular coordinates fall into an octagon-shaped acceptance window $\mathcal{W}$ whose area corresponds to a 4D unit cell of the original hypercubic lattice projected onto perpendicular space, i.e., $(x_\parallel,y_\parallel)\in AB$ if and only if $(x_\perp,y_\perp) \in \mathcal{W}$. 
Connecting the physical-space coordinates between `neighboring' points, i.e., pairs of points with unit distance, in $AB$ draws the Ammann-Beenker tiling as shown in Fig.~\ref{fig:ABT}. 
Note that the mapping between real space and configuration space is effectively identical to that between parallel and perpendicular space up to scaling and translation~\cite{Gottlob2023}.

In order to match the generated tilings to the sites of the 8QC, we employ the four lattice phases extracted according to Sec.~\ref{SM:reconst}, which shift the 4D lattice sites relative to the origin. In addition, we apply the affine transformation found in Sec.~\ref{SM:reconst} to the tiling to match the experimental image in Fig.~\ref{fig:QCrawimage}A. 

\section{Comparison with numerical simulation}
Exact numerical simulations of the continuous 2D many-body Hamiltonian $\hat{\mathcal{H}}$ in Eq.~\ref{equ:hamiltonian_cont}~\cite{Gautier2021} are generally intractable for larger system sizes. 
However, in this work, we are only interested in weak interactions where many-body correlations are minimal. Thus a mean-field approach is sufficient to describe the system.
The system is then described by the 2D Gross–Pitaevskii equation: 
\begin{equation}
    i\hbar \frac{\partial}{\partial t}\Psi(\mathbf{x},t)=\left(-\frac{\hbar^2\nabla^2}{2m}+V(\mathbf{x})+g_{\mathrm{2D}}|\Psi(\mathbf{x},t)|^2\right)\Psi(\mathbf{x},t),
    \label{eq:gpe}
\end{equation}
where $\Psi(\mathbf{x},t)$ is the mean-field wavefunction.
In particular, we calculate the ground state for various lattice depths from $1\,E_r$ to $4\,E_r$ using imaginary-time evolution implemented via a split-step Fourier method~\cite{Feit1982}.
The initial state for the simulation is a real and positive wavefunction that follows a Thomas-Fermi distribution whose width varies from 10-15 $\lambda_{\rm lat}$ depending on lattice depth. 
The energy of the simulated state decreases quickly in the beginning of the evolution and the decay slows down for long times.
We evolve for 6500-12,000 steps with an adaptive step size of $1, 0.5, {\rm or}  \ 0.25 \ \mu\mathrm{s}\cdot E_r/\hbar$ during the simulation, with each run having a variable number of steps to ensure the convergence of the imaginary-time evolution results.
Towards the end of the imaginary-time evolution, the relative energy difference between two successive steps drops below $10^{-6}$ and the final state can be considered to be the ground state.
To account for the dephasing stage at $8\,E_r$ in the experiment, we then time-evolve this ground state in real time to simulate the ramping up of the lattice depth and subsequent hold.

Instead of averaging over the full stack of 2D systems along the vertical direction, we only simulate a single, representative 2D system containing around 6000 atoms and taking into account the in-plane harmonic confinement. This number was chosen to match the observed cloud size for weak lattices in Fig.~\ref{fig:SF2BG}B. Its evolution with lattice depth matches the experiment for lattice depths up to $~2.5\,E_r$. The deviation in the BG phase is attributed to the effective freezing of the experimental cloud size due to the localized outer shell described in the main text.

The extracted configuration-space distributions are shown in Fig.~\ref{fig:SF2BG_ring}B and again show good agreement with the experiment for lattice depths up to$~2.5\,E_r$, above which the formation of the localized BG effectively freezes the local atom-number distributions in the experiment.

\subsection{Obtaining SF fraction from mean-field  simulation}\label{sec: SFF}
To extract the SF fraction from the above mean-field simulations, we simulate a homogeneous system with periodic boundary conditions, apply a phase gradient to the wavefunction, and measure the energy difference between the phase-imprinted state and the original ground state~\cite{Gautier2021}. 
We use a matching periodic approximant that renders the quasiperiodic potential compatible with the periodic boundary condition. To do this, we replace the factor $1/\sqrt{2}$ in the definition of the $\mathbf{k}_i$ in Eq.~\ref{eq:QC} by the rational approximation $29/41$ which is generated with the fifth and sixth Pell numbers, and set the system size to $41(\lambda/2)\times41(\lambda/2)$. 
The phase gradient is implemented via a boost to the kinetic term $\hbar^2(-i\nabla-\mathbf{q})^2/2m$ in Eq.~\ref{eq:gpe}.
We then obtain the ground state for this boosted Hamiltonian using imaginary-time evolution~\cite{Prez-Cruz2025}. For simplicity, we apply the boost in the $\mathrm{X}$ direction $\mathbf{q}=(q_x,0)$. 
The difference of the energies between ground states of the boosted Hamiltonian and the original one gives the SF fraction (or SF stiffness up to a factor):
\begin{equation}
    \label{eq:sf_frac}
    f_s=\lim_{\mathbf{q} \to 0}\frac{2m}{\hbar^2}\frac{E_\mathbf{q}-E_0}{\mathbf{q}^2},
\end{equation}
where $E_{\mathbf{q}}$ is the energy per particle of the ground state associated with the boosted Hamiltonian and $E_0$ is that for the original Hamiltonian.

\begin{figure}[!t]
    \centering
    \includegraphics[width=\linewidth]{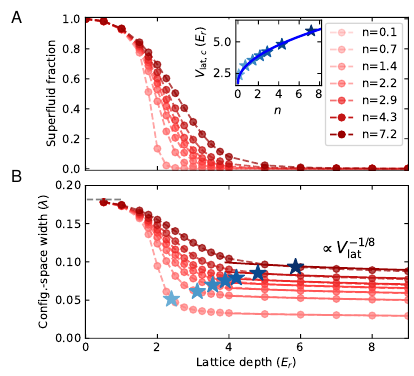}
    \caption{Simulated superfluid fraction and configuration-space width. (A) SF fraction versus lattice depth for various densities. Dashed lines are guides to the eye. We extract the critical lattice depths $V_{\mathrm{lat},c}$ by finding where the SF fraction drops below $0.01$. Inset shows $V_{\mathrm{lat},c}$ for various densities together with a fit to $V_{\mathrm{lat},c}=V^0_{\mathrm{lat},c}+A\sqrt{n}$ with $V^0_{\mathrm{lat},c}=1.78\,E_r$ and $A=1.47$. (B) Configuration-space width for same densities as in A. Red dashed lines are guides to the eye while the solid lines are fits to $BV_\mathrm{lat}^{-1/8}$ for  $V_\mathrm{lat}\geq4\,E_r$. The gray dashed line indicates the width of a uniformly filling octagon.}
    \label{fig:num_sim}
\end{figure}

The results are shown in Fig.~\ref{fig:num_sim}A for various densities $n$ in the 8QC and we extract the transition points from the superfluid fraction by heuristically defining it as the lattice depth at which the superfluid fraction falls below 1\%. As we increase the density, the transition points shift towards a higher lattice depth as shown in Fig.~\ref{fig:num_sim}A inset. The shift of the transition point scales as $\sqrt{n}$.

\subsection{Witnessing the SF-BG transition using the configuration-space width}
From the above simulations we can also extract the ground-state width in configuration space, see Fig.~\ref{fig:num_sim}B. 
Since the on-site energy increases from the center to the edge of the octagon, the width of the distribution in configuration space shrinks with increasing lattice depths $V_{\mathrm{lat}}$, which is also observed in our experiments as shown in Fig.~\ref{fig:SF2BG_ring}.
Starting from the deep SF, where the width is approximately constant and corresponds to a uniformly filled octagon, the width begins to drop faster and faster with increasing lattice depth and follows a qualitatively similar shape as the SF fraction. 
The stars in Fig.~\ref{fig:num_sim}B mark the critical lattice depths extracted in Sec.~\ref{sec: SFF}  and we find that the transition occurs at a density-dependent width, but always towards the end of the sharp decrease in configuration-space width, i.e., at around the lattice depth where the width turns flatter. 
Deep in the BG regime, the configuration-space width shows a very different behavior and decays much more slowly. Solid lines show power-law fits of the form $\propto V_{\mathrm{lat}}^{-1/8}$, where the exponent of $-1/8$ is expected from a mean-field treatment---see below.

\subsection{Derivation of the configuration-space width in deep BG regime}
In the deep BG regime, atoms are strongly localized and the effect of tunneling in the quasiperiodic Bose-Hubbard model of Eq.~\ref{equ:hamiltonian} is negligible. We hence set $J_{ij}=0\;\forall\{i,j\}$ and work in the atomic limit.
We further assume that close to the center of the octagon, the on-site interaction $U_i$ is a constant $U_0$. With this, the energy for a given density distribution in configuration space $n(\mathbf{\Phi})$ is:
\begin{equation}
    \label{eq:energy_config}
    \int \mathrm{d}^2\mathbf{\Phi} \left[\epsilon(\mathbf{\Phi})n(\mathbf{\Phi})+\frac{U_0}{2}n^2(\mathbf{\Phi})\right].
\end{equation}
Minimizing over the density distributions $n(\mathbf{\Phi})$ under the normalization condition $N=\int \mathrm{d}^2\mathbf{\Phi} n(\mathbf{\Phi})$ leads to a Thomas-Fermi-like distribution in configuration space
\begin{equation}
    \label{eq:den_dis_config}
    n(\mathbf{\Phi})= \begin{cases}
  \frac{\mu_0-\epsilon(\mathbf{\Phi})}{U_0}, &  \mathbf{\Phi} \le \mathbf{\Phi}_0, \\
  0, & \mathrm{otherwise},
\end{cases}
\end{equation}
where $\mu_0$ is the chemical potential in the center of the octagon and $\mathbf{\Phi}_0$ is the Thomas-Fermi-like radius of the atomic cloud in configuration space.
We also assume that the atomic cloud resides in a small region around the center of configuration space such that we can use a parabola to approximate the shape of the on-site energy shown in Fig.~\ref{fig:SF2BG_ring}A, i.e., $\epsilon(\mathbf{\Phi})=\alpha \mathbf{\Phi}^2$.
Substituting the density $n(\mathbf{\Phi})$ into the normalization integral for the total atom number, we obtain
\begin{equation}
    \label{eq:thomas_fermi_radius}
    \mathbf{\Phi}_0=\left(\frac{2\bar{n}}{\pi}\frac{U_0}{\alpha}\right)^{1/4},
\end{equation}
where $\bar{n}$ is the mean filling of each lattice site.
Given that $U_0\propto\sqrt{V_{\mathrm{lat}}}$ and $\alpha\propto V_{\mathrm{lat}}$, see \cite{Gottlob2023}, we arrive at the scaling behavior of the configuration-space width versus lattice depth:
\begin{equation}
    \label{eq:config_width_scale}
    \Delta_{c}\propto \mathbf{\Phi}_0 \propto V_{\mathrm{lat}}^{-1/8},
\end{equation} 
where $\Delta_{\mathrm{c}}$ is the configuration-space width. 

\FloatBarrier
\renewcommand{\addcontentsline}[3]{}
\end{document}